\documentclass[superscriptaddress,longbibliography,reprint]{revtex4-1}
\usepackage{graphicx}
\usepackage{amssymb}
\usepackage{epstopdf}
\usepackage{amsmath,dsfont, commath}
\usepackage{bm}
\usepackage{changes}
\usepackage{physics}
\usepackage{braket}
\usepackage{slashed} 
\usepackage{booktabs}
\usepackage{siunitx} 
\newcommand{\be}{\begin{equation}}
	\newcommand{\ee}{\end{equation}}
\newcommand{\bea}{\begin{eqnarray}}
	\newcommand{\eea}{\end{eqnarray}}
\newcommand{\ba}{\begin{array}}
	\newcommand{\ea}{\end{array}}

\newcommand{\bl}{\begin{flalign}}
	\newcommand{\enl}{\end{flalign}}

\makeatletter
\newsavebox{\@brx}
\newcommand{\llangle}[1][]{\savebox{\@brx}{\(\m@th{#1\langle}\)}%
	\mathopen{\copy\@brx\kern-0.5\wd\@brx\usebox{\@brx}}}
\newcommand{\rrangle}[1][]{\savebox{\@brx}{\(\m@th{#1\rangle}\)}%
	\mathclose{\copy\@brx\kern-0.5\wd\@brx\usebox{\@brx}}}
\makeatother

\usepackage[capitalize]{cleveref}

\begin{document}
	
	\title{First-Principles Strong-Field Large-Amplitude Real-Time Electron Dynamics}
	
	\author{Shuo-Yi Hu} 
	\author{Bing Gu}
	\email{gubing@westlake.edu.cn}
	\affiliation{Department of Chemistry \& Department of Physics, Westlake University, Hangzhou, Zhejiang 310030, China}
	
	\begin{abstract}
		Modeling large-amplitude electronic motion in molecules under strong laser fields is crucial for understanding strong-field chemical processes. 
		Such fields can drive correlated electrons beyond atom-centered Gaussian orbitals, whereas real-space grids extend beyond molecules but struggle with Coulomb singularities.
		We develop an orbital-optimized Gaussian-discrete variable representation (GDVR) for \textit{ab initio} time-dependent density matrix renormalization group (TDDMRG). 
		Transverse orbital optimization retains only one optimized orbital per longitudinal slice, preserving density-density interactions and a compact matrix-product-operator Hamiltonian. Longitudinal orbital contraction further reduces the static active space. 
		Applying GDVR to hydrogen chains, ground-state H$_{20}$ computations varying interatomic distance find three  distinct electronic states: Peierls, antiferromagnetic, and edge-localized states. Real-time H$_{10}$ calculations under a strong laser pulse reveal qualitative differences: Peierls charge remains localized, the antiferromagnetic state exhibits the largest dipole response, and edge-localized charge travels toward the absorbing region. 
		GDVR provides a compact basis enabling strongly correlated large-amplitude electronic dynamics, especially for quasi-one-dimensional systems.
		
	\end{abstract}
	\maketitle

	Strong-field experiments increasingly probe photoionization, charge migration, and high-harmonic generation in molecular and solid-state systems \cite{xie2021,calegari_ultrafast_2014,kraus_measurement_2015,matselyukh2022a,Ghimire2011a, worner2011, worner2010}, extending spectroscopy beyond traditional perturbative regimes \cite{krausz_attosecond_2009}. Interpreting these measurements requires \textit{ab initio} methods that resolve the underlying many-electron motion \cite{sato_time-dependent_2013,palacios2020}. For large-amplitude motion, the challenge is to treat electronic correlation accurately while allowing charge to move well beyond the molecular region \cite{worner2010, higuchi2014, wang2022}.

	Gaussian-type orbital (GTO) bases have been extremely successful in molecular electronic-structure calculations \cite{boys_electronic_1950}, but a driven wavepacket can enter regions outside the support of a finite atom-centered expansion. Adding diffuse functions or ghost centers increases that support \cite{coccia_optimal-continuum_2016}, but the required basis can grow rapidly when strong fields drive charge far from the nuclei. For H$_2^+$, continuum-optimized Gaussian functions reproduced important high-harmonic features but remained less efficient for continuum dynamics than real-space grids \cite{labeye_optimal_2018}.
	
	Real-space grids provide a natural description of extended electronic motion, with direct control over the simulation box, field coupling, and absorbing boundaries. Resolving Coulomb singularities nevertheless makes all-electron grid calculations demanding, and soft-Coulomb potentials are often adopted in model studies \cite{PhysRevA.66.023805}. Sliced Gaussian--discrete variable representations combine a longitudinal grid with transverse Gaussian functions, allowing the Coulomb interaction to be integrated over the transverse coordinates without softening. This approach has enabled accurate density matrix renormalization group (DMRG) calculations of strongly correlated quasi-one-dimensional systems \cite{stoudenmire_sliced_2017, gu_quantum_2025}. DMRG is well suited to these systems because its matrix product state (MPS) ansatz provides a compact description of electronic correlation.

	Time-dependent DMRG (TDDMRG) extends this treatment to electronic dynamics by propagating the MPS in time \cite{white_real-time_2004,daley_time-dependent_2004,paeckel2019, ma2022, ma2018}. GTO-based applications have addressed ultrafast molecular dynamics \cite{frahm_ultrafast_2019}, electronic response and ionization \cite{baiardi_electron_2021}, and charge migration \cite{wahyutama_simulating_2024}. A sliced basis offers the spatial reach needed for strong-field TDDMRG, but retaining many transverse orbitals on every slice makes repeated propagation costly. The challenge is to reduce this orbital space while maintaining accuracy and a compact matrix product operator (MPO) representation of the Hamiltonian.

	Here we develop an orbital-optimized GDVR approach for correlated electronic structure and real-time dynamics, building on the sliced-basis formulation previously used for static calculations \cite{gu_quantum_2025}. Transverse orbital optimization (TOO) retains one optimized orbital per slice, reducing the active space while preserving the density--density interaction and a compact MPO. We also generalize the molecular integrals to off-axis Gaussian centers and higher angular momentum, allowing geometries beyond co-centered linear arrangements. Longitudinal orbital contraction (LOC) further reduces the number of sites in static calculations. For dynamics, we retain the extended longitudinal grid and combine TDDMRG with a diagonal length-gauge field coupling and a complex absorbing potential.

	We test the representation on linear and planar H$_4$ and compare GTO and GDVR descriptions of Peierls, antiferromagnetic, and edge-localized H$_{20}$ states \cite{motta_ground-state_2020,su_solitons_1979,asboth_short_2016}. H$_{10}$ dynamics under 780-nm laser pulses then show how these electronic structures produce different spatial responses to the same laser pulse. An atom-centered cc-pVDZ comparison illustrates the role of the extended GDVR grid in resolving extended real-space motion.

\begin{figure*}[!t]
		\centering
			\includegraphics[width=0.8\linewidth]{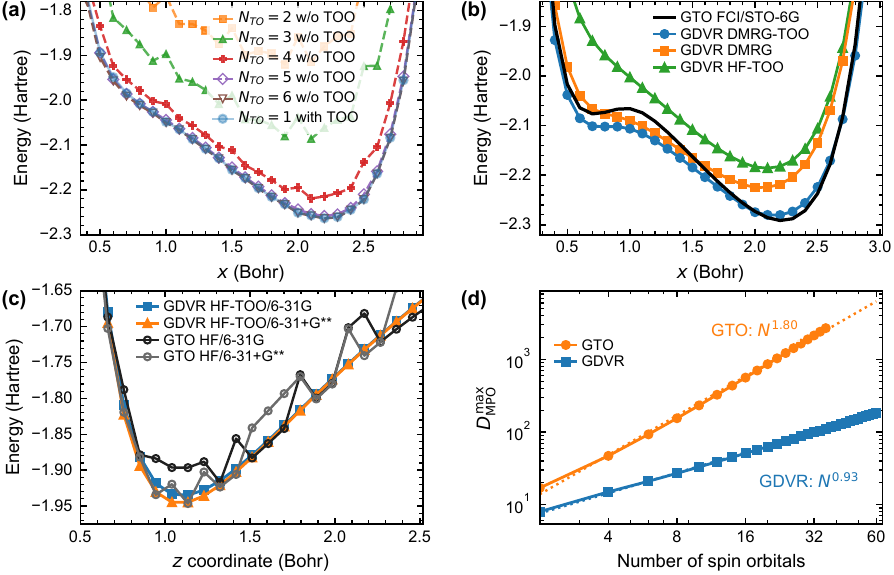}%
			\caption{Validation of the compact GDVR representation. (a) GDVR HF ground-state energies for linear H$_4$ obtained with one optimized transverse orbital per slice and with the full transverse variational space. (b) Ground-state energy of linear H$_4$ from GDVR HF-TOO, GDVR DMRG, and GDVR DMRG-TOO using STO-6G primitives as the GDVR transverse space, compared with the GTO full configuration-interaction/STO-6G reference. (c) Planar H$_4$ benchmark showing smooth GDVR energy curves and systematic energy lowering upon adding transverse $p$ functions. For vertices $(\pm z/2,\pm z/2)$ in the molecular plane, the plotted $z$ coordinate is the square side length of $H_{4}$. (d) Maximum MPO bond dimension for the GDVR and GTO Hamiltonians, constructed using the same spin-orbital site ordering and MPO-generation and compression procedures.}
		\label{fig:gdvr_validation}
	\end{figure*}

	To realize this combination of spatial reach and compactness, GDVR separates the longitudinal description from the transverse Gaussian functions around the nuclei. Starting from longitudinal DVR functions $\phi_n(z)$ and primitive transverse Gaussians $g_K(\boldsymbol\rho)$, with $\boldsymbol\rho=(x,y)$, the uncontracted sliced basis is composed of the products $g_K(\boldsymbol\rho)\otimes \phi_n(z)$. We variationally contract the transverse functions on each slice into one optimized orbital,
	\begin{equation}
		\chi_n(\mathbf r)=\sum_K d_{nK}g_K(\boldsymbol\rho) \otimes \phi_n(z)
		\label{eq:gdvr_compact_basis} 
	\end{equation}
	Here $\mathbf d_n^\dagger\mathbf S\mathbf d_n=1$ ensures normalization on each slice, and $S_{KL} = \int g_K^*(\boldsymbol\rho)g_L(\boldsymbol\rho)\,d\boldsymbol\rho$ is the overlap matrix between the primitive transverse Gaussians. 
	For $N_z \gg n_\text{e}$, the low average occupation per slice motivates transverse contraction. Figure~\ref{fig:gdvr_validation}(a) tests the accuracy of retaining one optimized orbital per slice.

	The contracted slice orbitals are orthonormal. With DVR quadrature for the potential terms, the electronic Hamiltonian becomes
	\begin{equation}
		\begin{aligned}
			\hat H_0
			&= \sum_{nm\sigma} h_{nm}a^\dagger_{n\sigma}a_{m\sigma}
			+ \sum_{n<m} v_{nm}\hat n_n\hat n_m \\
			&\quad + \sum_n U_n\hat n_{n\uparrow}\hat n_{n\downarrow}
			+ V_{\rm NN},
		\end{aligned}
		\label{eq:gdvr_density_hamiltonian}
	\end{equation}
	where $a_{n\sigma}$ ($a^\dagger_{n\sigma}$) denotes the electron annihilation (creation) operator satisfying the canonical anticommutation relations
	$\{a_{n\sigma},a^\dagger_{m\sigma'}\}=\delta_{nm}\delta_{\sigma\sigma'}$ and
	$\{a_{n\sigma},a_{m\sigma'}\}=\{a^\dagger_{n\sigma},a^\dagger_{m\sigma'}\}=0$,
	$\hat n_{n\sigma}=a^\dagger_{n\sigma}a_{n\sigma}$ and $\hat n_n=\sum_\sigma\hat n_{n\sigma}$ are the spin-resolved and total number operators. The core-Hamiltonian matrix element $h_{nm}=\braket{\chi_n|\hat h_{1e}|\chi_m}$ includes electronic kinetic energy and electron--nuclear attraction. The quantities $v_{nm}$ and $U_n$ are the inter-slice and on-site Coulomb interactions, respectively, and $V_\text{NN}$ is the nuclear repulsion energy. The two-electron term is a pairwise two-index coupling between slices rather than a general four-index interaction, reducing the MPO bond dimension in DMRG. The \textit{ab initio} Hamiltonian in the GDVR basis resembles a Hubbard model with long-range coupling. 
	
	The electron--nuclear attraction is included explicitly in the primitive one-electron block,
	\begin{equation}
		\begin{aligned}
			h_{nm}^{KL}
			&=T_{nm}^{(z)}S_{KL}
			+\delta_{nm}\left[T_{KL}^{(\rho)}
			+\sum_C V_{en}^{KL}\!\left(C;z_n-Z_C^{(z)}\right)\right],\\
			h_{nm}&=\sum_{KL}d_{nK}^{*}h_{nm}^{KL}d_{mL},
		\end{aligned}
		\label{eq:gdvr_one_electron_matrix_elements}
	\end{equation}
	where $T^{(z)}$ and $T^{(\rho)}$ are the longitudinal and transverse kinetic-energy matrices, respectively, and $V_{en}^{KL}$ is the attraction integral for a primitive transverse pair. And the inter-slice and on-site electron--electron interactions are
	\begin{equation}
		\begin{aligned}
			v_{nm}&=(nn|mm),\quad n\ne m,\qquad U_n=(nn|nn),\\
			(nn|mm)&=\iint
			\frac{|\chi_n(\mathbf r_1)|^2|\chi_m(\mathbf r_2)|^2}
			{|\mathbf r_1-\mathbf r_2|}
			\,d\mathbf r_1\,d\mathbf r_2.
		\end{aligned}
		\label{eq:gdvr_coulomb_matrix_elements}
	\end{equation}
	Detailed integral formulas, validity checks, and error benchmarks are provided in the Supporting Information.
	
	To optimize the transverse orbitals, we develop a sweep algorithm based on Newton's method. With the one- and two-electron density matrices fixed, each sweep updates one slice $\mathbf d_n$ while holding all other slices fixed. This is analogous to the DMRG sweep algorithm \cite{white_density_1992}. The coefficient vector $\mathbf d_n$ is determined by minimizing the energy subject to the normalization condition on each slice.  
	The local step is obtained from a normalization-constrained Newton equation using the analytic gradient and diagonal Hessian block. An adaptive level shift and step bound stabilize the update. After one or more sweeps, the Hamiltonian is rebuilt and the HF or DMRG state is reoptimized through a self-consistent-field calculation. Alternating orbital optimization with HF or DMRG wavefunction updates gives HF-TOO or DMRG-TOO, respectively. The details of the gradient, Hessian, constrained update, and convergence protocol are provided in the Supporting Information.
	For longer static chains, we introduce longitudinal orbital contraction (LOC), which trims the longitudinal space by retaining the most occupied natural orbitals and then localizes them by diagonalizing the projected position operator $\hat{z}$. This contraction reduces the number of DMRG sites but restores a general four-index interaction; the orbitals retain a spatial ordering. This approach is particularly useful for large $N_z$. 

	GDVR is particularly convenient for real-time strong-field dynamics
	because (i) the DVR is compatible with a complex absorbing potential (CAP) that prevents artificial reflections from the boundaries, which is essential for strong-field dynamics; and (ii) the length-gauge field coupling is diagonal in the GDVR basis, unlike in a GTO basis. The electric-dipole coupling and its propagator are
	\begin{equation}
		\begin{aligned}
			\hat H_{\rm E}(t) &= E_z(t)\sum_{n\sigma}z_n\hat n_{n\sigma}, \\
			e^{-i\tau\hat H_{\rm E}(t)}
			&= \bigotimes_n \operatorname{diag}\!\left(1,u_n,u_n,u_n^2\right)_n ,
		\end{aligned}
		\label{eq:length_gauge_field}
	\end{equation}
	where $u_n=\exp[-i\tau E_z(t)z_n]$ and the local basis is $\{|0\rangle,|\uparrow\rangle,|\downarrow\rangle,|\uparrow\downarrow\rangle\}$. The factorized propagator is exactly a bond-dimension-one MPO. We combine this local field step with an abelian one-site projector-splitting time-dependent variational principle (TDVP) propagation of $\hat H_0$ \cite{paeckel2019}. The propagation algorithm is summarized in the Computational Methods and Supporting Information.

	We first assess ground-state accuracy for hydrogen chains up to H$_{20}$, then examine the strong-field dynamics of H$_{10}$. Figure~\ref{fig:gdvr_validation} tests the longitudinal description with strongly correlated linear H$_4$ and the transverse flexibility with planar H$_4$.
	The correlated linear H$_4$ benchmark in Fig.~\ref{fig:gdvr_validation}(b) used $N_z=128$ longitudinal DVR basis functions in the range $z\in(-L_z,L_z)$, with $L_z=6$ Bohr, and a maximum MPS bond dimension $D=40$. For linear H$_4$, TOO substantially reduces the error of a fixed transverse orbital (Fig.~\ref{fig:gdvr_validation}(a)). With one optimized orbital per slice, the average error relative to the full transverse-space HF reference is 0.825 m$E_h$ per atom over the scanned range. DMRG-TOO remains stable through the strongly correlated region (Fig.~\ref{fig:gdvr_validation}(b)). 
	For planar H$_4$, GDVR HF-TOO gives smooth energy scans along the distorted-square coordinate. Adding transverse $p$ character systematically lowers the energy (Fig.~\ref{fig:gdvr_validation}(c)). The Hamiltonian with one transverse orbital per slice has a much smaller optimized MPO bond dimension than the dense four-index GTO Hamiltonian (Fig.~\ref{fig:gdvr_validation}(d)). Together, panels (a) and (d) show that TOO approaches the full transverse-space HF accuracy while retaining the compact Hamiltonian needed for tractable DMRG and TDDMRG. Additional DMRG bond-dimension and grid-convergence tests are reported in the Supporting Information.

	We next test whether the optimized representation resolves the correlated electronic states that motivate the dynamics. For H$_{20}$, the nearest-neighbor distance is parameterized as $d_i=d_0+(-1)^i\delta$, $i=1,\ldots,19$, with $d_0=1.5~\text{\AA}$. Changing the sign of $\delta$ exchanges the terminating bonds of the open chain and connects the edge-localized, antiferromagnetic, and Peierls states of the finite chain.

	\begin{figure*}[!t]
		\centering
			\includegraphics[width=0.9\linewidth]{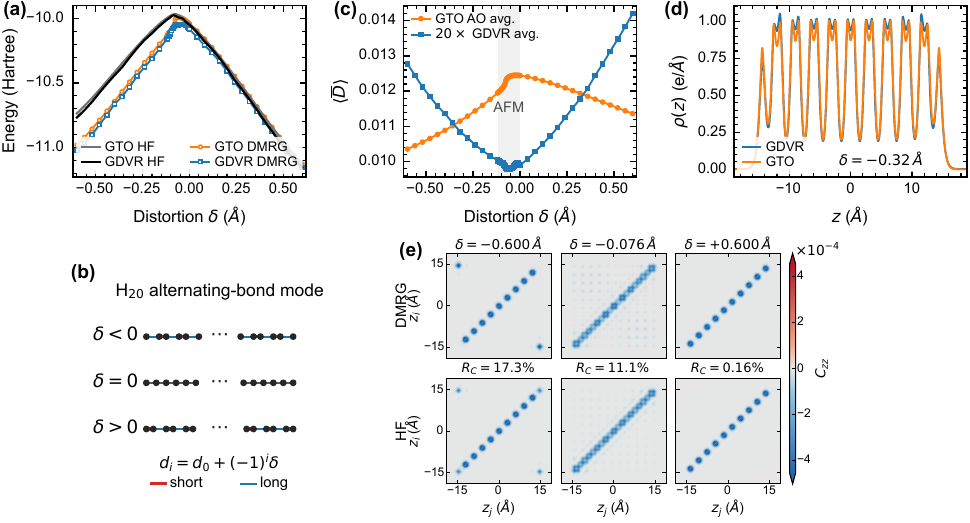}%
			\caption{Static electronic structure of the bond-alternated H$_{20}$ chain. (a) HF and singlet DMRG ($D = 400$) ground-state energies obtained in matched spaces of 12 active spatial orbitals for both GTO and LOC-GDVR. (b) Schematic of the bond-alternation coordinate $\delta$. (c) Mean local-orbital double occupation $\langle \overline{D}\rangle$ in each representation. Because this quantity is representation dependent, the GDVR values are multiplied by 20 solely for visibility. The shaded region marks the antiferromagnetic (AFM) window. (d) Representative axial charge density at $\delta=-0.32~\text{\AA}$ for both GTO and GDVR. (e) Representative connected spin-correlation maps $C_{zz}$ from singlet DMRG and HF at $\delta=-0.600$, $-0.076$, and $+0.600~\text{\AA}$, plotted with one common 99th-percentile-clipped color scale for all heat maps; diagonal elements are masked to emphasize intersite correlations. The labels $R_C=\|C_{\rm DMRG}-C_{\rm HF}\|_{F,\mathrm{off}}/\|C_{\rm HF}\|_{F,\mathrm{off}}$ give the relative off-diagonal spin-correlation difference as a percentage, where $\|C\|_{F,\mathrm{off}}^2=\sum_{i\ne j}|C_{zz}^{ij}|^2$. 
			}
		\label{fig:h20_regime_map}
	\end{figure*}

	The H$_{20}$ GDVR calculations used $N_z=511$ longitudinal points over $z\in[-L_z,L_z]$ with $L_z=36$ Bohr, retained 20 electrons in 12 active spatial orbitals, and used $D=400$. The GTO calculations used the same 58 nuclear geometries, 20 electrons in 12 active spatial orbitals, and $D=400$, with the STO-6G contraction coefficients relaxed variationally. Figure~\ref{fig:h20_regime_map} combines the energetic and real-space signatures along this bond-alternation coordinate. Across the 58 matched geometries, GDVR-DMRG lowers the total singlet ground-state energy relative to GTO-DMRG by $3.75$--$61.72$ m$E_h$, with a mean lowering of $38.11$ m$E_h$ for H$_{20}$. 
	
	We characterize these states using the real-space density and connected slice-spin correlations $C_{zz}^{ij}=\langle \hat S_i^z\hat S_j^z\rangle-\langle \hat S_i^z\rangle\langle \hat S_j^z\rangle$, where $\hat S_i^z=\frac{1}{2}(\hat n_{i\uparrow}-\hat n_{i\downarrow})$ is the spin operator on GDVR slice $i$. The suppressed double occupation in the antiferromagnetic window of Fig.~\ref{fig:h20_regime_map}(c) accompanies the extended alternating spin correlations in Fig.~\ref{fig:h20_regime_map}(e). 
	Both DMRG and HF show three distinct patterns: end-dominated correlations for the edge-localized state, extended alternating correlations for the antiferromagnetic state, and local bond-paired correlations for the Peierls state. The relative off-diagonal differences are $R_C=17.3\%$, $11.1\%$, and $0.16\%$ for the edge-localized, antiferromagnetic, and Peierls states, respectively. The near agreement in the Peierls state is consistent with its bond-paired character, whereas the other two geometries show larger deviations from HF. These signatures define the electronic states compared under strong fields below.
	Figure~\ref{fig:h20_regime_map}(d) shows that the GTO density is more localized around the nuclei than the GDVR density. 

	We next examine how these three electronic structures respond to a strong laser field. We consider H$_{10}$ with average spacing $d_0=1.8$ Bohr and bond-alternation amplitudes $\delta=-0.40$, $-0.05$, and $+0.40$ Bohr, corresponding to the edge-localized, antiferromagnetic, and Peierls states, respectively. For real-time evolution, the GDVR basis was used directly without LOC. Here $N_z=64, L_z=18$ Bohr, and $D=40$.
	Each state was driven by a two-cycle, 780-nm pulse with electric field 
	\begin{equation}
	E_z(t)=
	E_0\sin^2\!\left(\dfrac{\pi t}{T}\right)\sin(\omega t), \quad 0\le t\le T.
	\end{equation}
	We employed two field amplitudes corresponding to peak intensities of $1\times10^{13}$ and $5\times10^{14}$ W/cm$^2$; the detailed pulse parameters are given in the Computational Methods. A quadratic complex absorbing potential of width 3.5 Bohr and strength $\eta_{\rm CAP}=1$ a.u. was placed at each end of the simulation box, giving $\hat H_{\rm eff}(t)=\hat H(t)-i\hat W$. This setup probes local intrabond polarization in the Peierls state, collective polarization with suppressed double occupation in the antiferromagnetic state, and motion of weakly bound edge charge in the edge-localized state. For comparison, we also used an atom-centered cc-pVDZ calculation with 10 electrons in 14 active spatial orbitals and $D=40$ for the antiferromagnetic state to illustrate the spatial limitation of this compact atom-centered orbital space.

	\begin{figure*}[!t]
		\centering
		\includegraphics[width=0.9\linewidth]{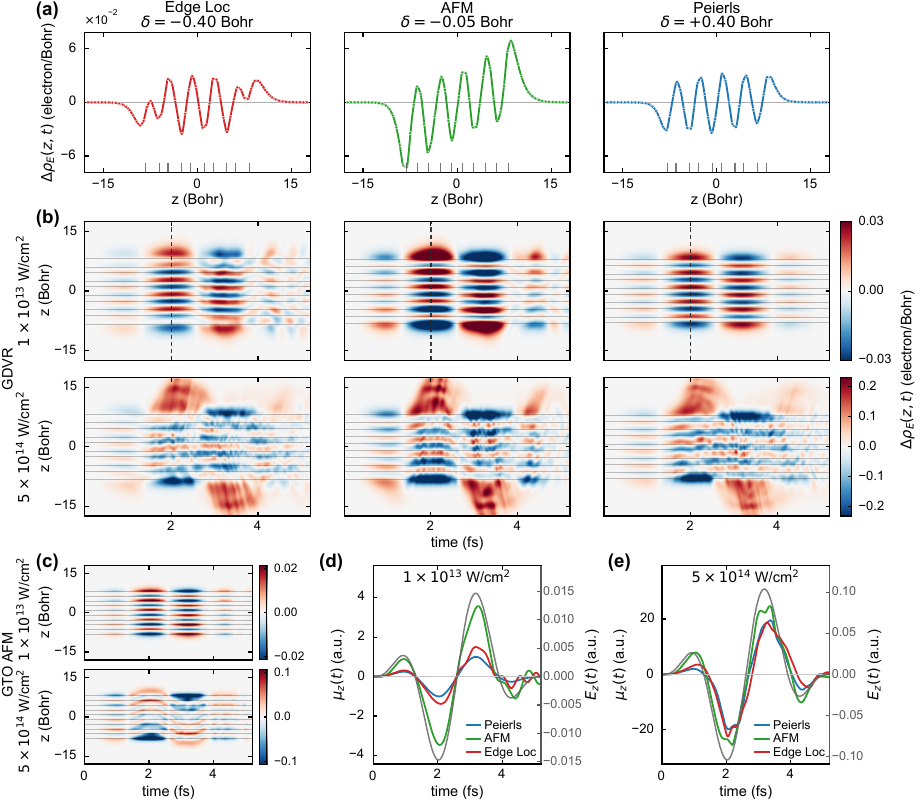}%
			\caption{Strong-field electronic motion in three linear H$_{10}$ geometries. (a) Weak-field GDVR density-response slices, $\Delta\rho_E(z,t)=\rho_E(z,t)-\rho_{E=0}(z,t)$, at $t=2$ fs for the edge-localized, antiferromagnetic (AFM), and Peierls states (left to right). Circles mark the 64 GDVR grid values, solid curves are shape-preserving interpolation guides, and gray ticks mark the nuclear positions. (b) GDVR-TDDMRG density response $\Delta\rho_E(z,t)=\rho_E(z,t)-\rho_{E=0}(z,t)$ for the three states under $1\times10^{13}$ and $5\times10^{14}$ W/cm$^2$ pulses, with a common color scale within each intensity. Vertical dashed lines mark the time used for the slices in panel (a). (c) TDDMRG with a cc-pVDZ GTO basis for the antiferromagnetic (AFM) state. (d, e) Field-induced dipole responses $\mu_z(t) \equiv \mu_z^E(t) - \mu_z^{E=0}(t)$ for the three states together with the applied laser field. GDVR observables are evaluated from the normalized state during CAP propagation, as defined in the Supporting Information.}
		\label{fig:h10_td_dmrg}
	\end{figure*}

	Figure~\ref{fig:h10_td_dmrg} compares the spatial structure of the field-induced density response with its integrated dipole signature in the three electronic states. Near the first major field excursion, the $t=2$ fs slices in panel (a) show alternating density gains and losses at sites throughout the AFM chain, revealing a chain-spanning redistribution. By comparison, the Peierls profile separates into repeated short-range features associated with the dimerized structure, whereas the edge-localized profile extends farther from the chain center than the Peierls profile and toward the absorbing region.

	The heat maps in panel (b) show that these state-specific spatial patterns persist over the weak-field dynamics. Increasing the intensity from $1\times10^{13}$ to $5\times10^{14}$ W/cm$^2$ produces large-amplitude displacement after the field maximum. The Peierls response remains comparatively localized, while the terminal response of the edge-localized state reaches farther toward the absorbing region. The cc-pVDZ calculation for the antiferromagnetic state in Fig.~\ref{fig:h10_td_dmrg}(c) captures field-driven polarization within the molecular region but lacks the extended outgoing density support resolved by the GDVR grid. Figure~S6 further shows that the cc-pVDZ polarization response is weaker and more spatially confined.

	The induced dipoles in panels (d) and (e) complement the spatial density maps. The AFM state produces the largest induced dipole at both intensities, consistent with the chain-spanning redistribution visible in the spatial maps. The Peierls response retains repeated, spatially partitioned features, whereas the edge-localized response is dominated by terminal density displaced over a longer distance; the latter can therefore be spatially extended without producing the largest integrated dipole. For these finite chains and pulse parameters, bond alternation selects distinct patterns of electronic motion: intradimer polarization, redistribution across the chain, and outward displacement of terminal charge.


	To summarize, we have developed an orbital-optimized GDVR for \textit{ab initio} TDDMRG calculations of large-amplitude electronic motion. Generalized integrals extend the formulation beyond co-centered linear geometries, TOO preserves a compact density--density Hamiltonian with one optimized orbital per slice, and LOC reduces the static active space. H$_4$ validates the representation, while finite-space H$_{20}$ and finite-$D$ H$_{10}$ calculations reveal qualitative differences among Peierls, antiferromagnetic, and edge-localized states. In particular, the extended GDVR grid resolves chain-spanning and outward-moving density that is more spatially confined in the compact cc-pVDZ comparison. The resulting representation allows correlated electronic motion to be followed from individual bonds to regions beyond the chain.
	
	\section*{Computational Methods}

	All methods presented here are implemented in the open-source \textsc{PyQED} package \cite{xie2026}. The static H$_4$ and H$_{20}$ DMRG calculations used spin-orbital MPS chains with local dimension two; the spin-up and spin-down orbitals of each spatial orbital were placed on adjacent sites. For H$_{10}$, the two spin orbitals associated with each spatial orbital were grouped into one four-state MPS site with local basis $\{|0\rangle,|\uparrow\rangle,|\downarrow\rangle,|\uparrow\downarrow\rangle\}$. This spatial-orbital site convention was used for both the ground-state DMRG optimization and the subsequent TDVP propagation. The two site conventions differ only in the local grouping of the same fermionic Fock space. All DMRG calculations employed a block-sparse $U(1)_{\rm charge}\times U(1)_{S_z}$ representation with a fixed global sector $(N_e,2S_z)$. For the H$_{20}$ ground state, the singlet was additionally targeted by minimizing the spin-penalized Hamiltonian $\hat H_{\rm SP}=\hat H+\lambda_S\hat{\mathbf S}^2$ with $\lambda_S=0.01$ for both GDVR and GTO. The resulting states satisfied $\langle\hat{\mathbf S}^2\rangle<1.1\times10^{-7}$ across the bond-alternation scan.

	Hamiltonian MPOs were generated from ordered fermionic operator strings using a \textsc{PyQED} implementation adapted from the bipartite-graph AutoMPO construction of Ren et al.~\cite{ren_general_2020}. The same symbolic term-merging and compression pipeline was applied to the GDVR, LOC-GDVR, and GTO Hamiltonians. Hamiltonian terms with coefficients smaller in magnitude than $10^{-10}$ were discarded during MPO generation, and elements of the dense MPO tensors were thresholded at the same level after construction. The one-particle and tensor-network spaces were controlled by $N_z$ and $D$, respectively. The Supporting Information provides representative H$_4$ convergence tests with respect to $D$. The HF-TOO orbital-optimization loop was terminated when the energy change between macroiterations fell below $10^{-6}\,E_h$; DMRG-TOO calculations were terminated after 10 alternating TOO and DMRG sweeps.

	Starting from the optimized H$_{10}$ ground-state MPS, the dynamics were propagated using the one-site projector-splitting TDVP with a time step $\Delta t=0.1$ a.u. For the GTO calculation of the antiferromagnetic H$_{10}$ chain, the cc-pVDZ Hamiltonian was restricted to an active space of 10 electrons in 14 spatial orbitals. Both the ground-state DMRG and real-time TDVP calculations used $D=40$, and the GTO propagation used $\Delta t=0.1$ a.u., matching the GDVR propagation. Because one-site TDVP preserves the MPS bond dimension during each step, the propagated variational space was controlled by the specified $D$. The projected local exponentials were evaluated in a Krylov space of dimension 12 with a tolerance of $10^{-13}$. For the GDVR calculations, the diagonal field and complex-absorbing-potential factors were applied in a
	symmetric Strang split around the field-free TDVP step. The GTO comparison used midpoint field sampling and no complex absorbing potential. In atomic units, the two-cycle pulse used $\omega=0.0584146$, $T=215.124$, and $E_0=0.0168803$ or $0.119362$. Further implementation details are provided in the Supporting Information.

\section*{Acknowledgments}
This work is supported by the National Natural Science Foundation of China (Grant Nos. 22473090 and 92356310).

\section*{Supporting Information}
GDVR basis and integral derivations and validation; transverse orbital optimization and longitudinal orbital contraction; reduced-density-matrix transformations; static DMRG implementation and convergence tests; longitudinal grid convergence; TDDMRG propagation, pulse and absorber parameters, and additional GDVR/GTO comparisons.

\bibliographystyle{apsrev4-1}

\makeatletter
\immediate\write\@auxout{\string\citation{apsrev41Control}}
\makeatother
\bibliography{references}

\end{document}


\title{Supplemental Material for Strong-Field Large-Amplitude Real-Time Electronic Dynamics from First Principles}
\author{Shuo-Yi Hu}
\author{Bing Gu}
\affiliation{Department of Chemistry \& Department of Physics, Westlake University,
Hangzhou, Zhejiang 310030, China}
\maketitle

This Supplemental Material provides technical details and additional numerical checks supporting the main text. We first define the Gaussian--discrete variable representation (GDVR) basis and tabulate the required integrals. We then describe transverse orbital optimization (TOO), longitudinal orbital contraction (LOC), relocalization, the back-transformation of reduced density matrices, and the TDDMRG implementation. Production parameters are stated in the corresponding sections.

\section{GDVR basis and interaction integrals}
\label{si:gdvr_basis}

\subsection{Longitudinal sine-DVR representation}

The longitudinal coordinate $z$ is represented by a finite sine DVR on the interval $[z_{\min},z_{\max}]$ with length $L=z_{\max}-z_{\min}$.  The underlying particle-in-a-box functions are
\begin{equation}
  \eta_k(z)=
  \sqrt{\frac{2}{L}}
  \sin\!\left[\frac{k\pi(z-z_{\min})}{L}\right],
  \qquad k=1,\ldots,N_z .
\end{equation}
The associated DVR grid points are
\begin{equation}
  z_n=z_{\min}+\frac{n}{N_z+1}L,
  \qquad n=1,\ldots,N_z,
\end{equation}
and the transformation from sine/FBR functions to DVR functions is
\begin{equation}
  U_{nk}=\sqrt{\frac{2}{N_z+1}}
  \sin\!\left(\frac{\pi nk}{N_z+1}\right).
\end{equation}
The longitudinal DVR function used below is therefore
\begin{equation}
  \phi_n(z)=\sum_{k=1}^{N_z}U_{nk}\eta_k(z),
  \qquad
  \phi_n(z_m)=\sqrt{\frac{N_z+1}{L}}\,\delta_{nm}.
\end{equation}
Local potentials are evaluated with the DVR quadrature, so that
$\langle z_n|V(z)|z_m\rangle\simeq V(z_n)\delta_{nm}$, while the
longitudinal kinetic-energy matrix is obtained by transforming the diagonal
sine-basis kinetic energy,
\begin{equation}
  T^{(z)}_{nm}=
  \sum_{k=1}^{N_z}
  U_{nk}\,
  \frac12\left(\frac{k\pi}{L}\right)^2
  U_{mk}.
\end{equation}
The convergence tests used to choose the grid spacing are given in Fig.~\ref{si:fig_integrals}.

Other types of DVR can be used by replacing the kinetic-energy matrix elements for the chosen grid.

\subsection{Transverse Gaussian contraction}

On each DVR slice, transverse electronic structure is described by primitive
Gaussian functions $g_K(\boldsymbol\rho)$, with
$\boldsymbol\rho=(x,y)$.  In the compact one-transverse-orbital-per-slice
limit used for the main GDVR Hamiltonian, the spatial orbital on slice $n$ is
\begin{equation}
  \chi_n(\mathbf r)=\phi_n(z)\varphi_n(\boldsymbol\rho),
  \qquad
  \varphi_n(\boldsymbol\rho)=\sum_K d_{nK}g_K(\boldsymbol\rho),
\end{equation}
with the slice-local normalization constraint
\begin{equation}
  \mathbf d_n^\dagger\mathbf S\mathbf d_n=1,
  \qquad S_{KL}=\langle g_K|g_L\rangle .
\end{equation}
For comparisons involving multiple transverse orbitals per slice, the index $\mu$ is retained in $\chi_{n\mu}$ and the transverse orbitals are orthonormal within each slice.  
Throughout the paper, we distinguish three one-particle spaces: conventional atom-centered Gaussian-type orbitals, unoptimized primitive GDVR transverse orbitals, and TOO GDVR transverse orbitals.

The primitive transverse orbitals are two-dimensional Cartesian Gaussians,
\begin{equation}
  g_K(\boldsymbol\rho)=
  (x-X_K)^{l_{xK}}(y-Y_K)^{l_{yK}}
  \exp[-\alpha_K|\boldsymbol\rho-\mathbf R_K|^2],
  \qquad \mathbf R_K=(X_K,Y_K).
  \label{si:eq_2d_primitive}
\end{equation}
The normalization prefactors of the Cartesian Gaussian primitives are not included in Eq.~\eqref{si:eq_2d_primitive}.  All primitive integrals reported below are therefore evaluated in an unnormalized primitive basis.  The physical normalization is restored at the operator level through the primitive overlap matrix.  In an uncontracted primitive calculation, this gives the usual generalized eigenvalue problem,
\begin{equation}
  \mathbf H\mathbf C=\mathbf S\mathbf C\boldsymbol\epsilon,
  \qquad S_{KL}=\langle g_K|g_L\rangle ,
\end{equation}
whereas in the one-transverse-orbital GDVR basis the same overlap matrix enters the slice-local normalization condition $\mathbf d_n^\dagger\mathbf S\mathbf d_n=1$.  Thus no separate primitive normalization constants are required; they are consistently absorbed by the overlap metric and by the optimized contraction coefficients.
The linear H$_4$, H$_{10}$, and H$_{20}$ calculations used STO-6G Gaussian primitives as the transverse optimization space. The planar H$_4$ calculations used primitives from 6-31G and 6-31+G**, with the latter retaining transverse $p$ character. In all cases, the optimized coefficients $d_{nK}$ are slice dependent and are not constrained to the original atom-centered contractions.

\subsection{Collocated electronic Hamiltonian}

In the one-transverse-orbital-per-slice limit, the GDVR Hamiltonian without longitudinal contraction is
\begin{equation}
  \hat H_0=
  \sum_{nm\sigma}h_{nm}a^\dagger_{n\sigma}a_{m\sigma}
  +\frac12\sum_{n\ne m}v_{nm}\hat n_n\hat n_m
  +\sum_n U_n\hat n_{n\uparrow}\hat n_{n\downarrow}
  +V_{\rm NN}.
  \label{si:eq_gdvr_hamiltonian}
\end{equation}
Here $\hat n_n=\sum_\sigma a^\dagger_{n\sigma}a_{n\sigma}$, $h_{nm}$ contains the longitudinal kinetic energy, transverse kinetic energy, and electron--nuclear interactions, $v_{nm}$ is the inter-slice density--density interaction, and $U_n$ is the same-slice opposite-spin interaction.  The reduction from a dense four-index electron-repulsion tensor to the pairwise couplings $v_{nm}$ and $U_n$ is the origin of the compact MPO behavior shown in Fig.~1(d) of the main text.

All one- and two-electron matrix elements are first evaluated in the unnormalized primitive transverse basis and then contracted with the coefficients $d_{nK}$ using the overlap-metric normalization described above.  The primitive transverse overlap and kinetic-energy matrices are $S_{KL}=\langle g_K|g_L\rangle$ and $T^{(\rho)}_{KL}=\langle g_K|-\frac12\nabla_\rho^2|g_L\rangle$.  For two $s$-type primitives,
\begin{equation}
  \Omega_{KL}(\boldsymbol\rho)=g_K(\boldsymbol\rho)g_L(\boldsymbol\rho)
  =K_{KL}\exp[-p|\boldsymbol\rho-\mathbf P_{KL}|^2],
  \label{si:eq_gaussian_product}
\end{equation}
where
\begin{equation}
  p=\alpha_K+\alpha_L,\qquad
  \mathbf P_{KL}=\frac{\alpha_K\mathbf R_K+\alpha_L\mathbf R_L}{p},
  \qquad
  K_{KL}=\exp\!\left[-\frac{\alpha_K\alpha_L}{p}|\mathbf R_K-\mathbf R_L|^2\right].
\end{equation}
Linear molecules with all nuclei and transverse primitive centers co-centered on the molecular axis admit closed analytic $s$-type attraction and repulsion integrals, consistent with the formulas reported in Ref.~\cite{gu_quantum_2025}.  General off-axis geometries are evaluated by a common three-branch dispatcher.  The implementation first uses the exact co-centered branch when applicable, then the far-field Gaussian-expansion branch.  Near-field cases are redirected to one-dimensional Hankel quadrature when the far-field fit is not accurate enough.

For a nucleus of charge $Z_C$ at transverse position $\mathbf R_C$, the primitive electron--nuclear attraction integral on slice $n$ is
\begin{equation}
  V^{KL}_{en}(C;\Delta z)
  =
  -Z_C
  \int
  \frac{\Omega_{KL}(\boldsymbol\rho)}
  {\sqrt{|\boldsymbol\rho-\mathbf R_C|^2+\Delta z^2}}
  d\boldsymbol\rho,
  \qquad
  \Delta z=z_n-Z_C^{(z)} .
\end{equation}
When the Gaussian product center is directly above the nucleus, so that $R=|\mathbf P_{KL}-\mathbf R_C|=0$, the integral reduces to the exact closed form
\begin{equation}
  V^{KL}_{en}(C;R=0)
  =
  -Z_C K_{KL}\frac{\pi^{3/2}}{\sqrt p}
  e^{p\Delta z^2}\operatorname{erfc}(\sqrt p|\Delta z|).
  \label{si:eq_en_centered}
\end{equation}
For far-field cases, the Prony/Gaussian branch approximates the shifted Coulomb kernel by
\begin{equation}
  \frac{1}{\sqrt{\rho^2+\Delta z^2}}
  \simeq
  \sum_{\ell=1}^{N_{\rm fit}}
  \eta_\ell(\Delta z)e^{-\xi_\ell(\Delta z)\rho^2},
  \label{si:eq_coulomb_fit}
\end{equation}
which gives the algebraic contraction
\begin{equation}
  V^{KL}_{en}(C;\Delta z)
  \simeq
  -Z_C K_{KL}
  \sum_\ell
  \eta_\ell(\Delta z)
  \frac{\pi}{p+\xi_\ell}
  \exp\!\left[
  -\frac{p\xi_\ell}{p+\xi_\ell}
  |\mathbf P_{KL}-\mathbf R_C|^2
  \right].
  \label{si:eq_en_fit}
\end{equation}
The accuracy of this far-field attraction branch was checked directly for co-centered $s$-type Gaussian products.  In this limit the test integral is
$\int d\boldsymbol\rho\,\exp(-\gamma\rho^2)/\sqrt{\rho^2+\Delta z^2}$, with $\gamma=\alpha_K+\alpha_L$.  Table~\ref{si:tab_coulomb_integrals_error} compares the Gaussian expansion with high-accuracy numerical quadrature.
\begin{table}[!htbp]
  \centering
  \setlength{\tabcolsep}{4.5pt}
  \caption{Validation of the far-field Gaussian representation for the electron--nuclear attraction branch.  The table compares the minimax Gaussian expansion with direct SciPy quadrature for co-centered $s$-type Gaussian products over diffuse, intermediate, and compact product exponents $\gamma$ and axial separations $\Delta z$.  The numerical quadrature used absolute and relative tolerances of $10^{-20}$; the maximum relative error is $O(10^{-10})$.}
  \label{si:tab_coulomb_integrals_error}
  \begin{tabular}{rrrrr}
    \hline\hline
    $\gamma$ & $\Delta z$ & Numerical integral & Absolute error & Relative error \\
    \hline
    $2.0\times10^{-3}$ & $0.05$ & $1.241981\times10^{2}$ & $2.71\times10^{-10}$ & $2.18\times10^{-12}$ \\
    $2.0\times10^{-3}$ & $1.00$ & $1.184693\times10^{2}$ & $1.17\times10^{-10}$ & $9.86\times10^{-13}$ \\
    $2.0\times10^{-3}$ & $20.00$ & $5.705695\times10^{1}$ & $1.74\times10^{-10}$ & $3.04\times10^{-12}$ \\
    $2.0$ & $0.05$ & $3.641930$ & $1.03\times10^{-11}$ & $2.82\times10^{-12}$ \\
    $2.0$ & $1.00$ & $1.323770$ & $9.74\times10^{-12}$ & $7.36\times10^{-12}$ \\
    $2.0$ & $20.00$ & $7.849082\times10^{-2}$ & $3.34\times10^{-11}$ & $4.25\times10^{-10}$ \\
    $2.0\times10^{3}$ & $0.05$ & $2.892732\times10^{-2}$ & $5.24\times10^{-13}$ & $1.81\times10^{-11}$ \\
    $2.0\times10^{3}$ & $1.00$ & $1.570404\times10^{-3}$ & $7.70\times10^{-13}$ & $4.90\times10^{-10}$ \\
    $2.0\times10^{3}$ & $20.00$ & $7.853977\times10^{-5}$ & $4.22\times10^{-14}$ & $5.37\times10^{-10}$ \\
    \hline\hline
  \end{tabular}
\end{table}
When the axial separation is small, the Gaussian expansion no longer gives the required accuracy for the sampled transverse support.  These near-field cases are therefore evaluated from the $s$-type reference integral.  The resulting nonsingular one-dimensional Hankel quadrature is
\begin{equation}
  V^{KL}_{en}(C;\Delta z)
  =
  -Z_C K_{KL}\frac{\pi}{p}\int_0^\infty dk\,
  e^{-k|\Delta z|-k^2/(4p)}
  J_0(k|\mathbf P_{KL}-\mathbf R_C|),
  \label{si:eq_en_hankel}
\end{equation}
where $J_0$ is the zeroth-order Bessel function.
The primitive one-electron block and its contracted one-orbital-per-slice matrix element are then
\begin{equation}
  h_{nm}^{KL}
  =
  T_{nm}^{(z)}S_{KL}
  +
  \delta_{nm}
  \left[
    T_{KL}^{(\rho)}
    +
    \sum_C V_{en}^{KL}(C;z_n-Z_C^{(z)})
  \right],
  \qquad
  h_{nm}=\sum_{KL}d_{nK}^{*}h_{nm}^{KL}d_{mL}.
\end{equation}

The electron--electron term follows the same exact, far-field, and near-field organization.  For finite transverse extent, the inter-slice interaction is
\begin{equation}
  v_{nm}=
  \iint
  |\varphi_n(\boldsymbol\rho_1)|^2
  \frac{1}{\sqrt{|\boldsymbol\rho_1-\boldsymbol\rho_2|^2+(z_n-z_m)^2}}
  |\varphi_m(\boldsymbol\rho_2)|^2
  d\boldsymbol\rho_1d\boldsymbol\rho_2 .
\end{equation}
Inserting $\varphi_n(\boldsymbol\rho)=\sum_K d_{nK}g_K(\boldsymbol\rho)$ gives
\begin{equation}
  v_{nm}
  =
  \sum_{KLMN}
  d_{nK}^{*}d_{nL}\,
  (KL|MN)_{z_n-z_m}\,
  d_{mM}^{*}d_{mN},
  \qquad U_n=v_{nn}.
\end{equation}
The primitive electron-repulsion integral is
\begin{equation}
  (KL|MN)_{\Delta z}=
  \iint
  \frac{g_K^{*}(\boldsymbol\rho_1)g_L(\boldsymbol\rho_1) g_M^{*}(\boldsymbol\rho_2)g_N(\boldsymbol\rho_2)}
  {\sqrt{|\boldsymbol\rho_1-\boldsymbol\rho_2|^2+\Delta z^2}}
  d\boldsymbol\rho_1d\boldsymbol\rho_2 .
  \label{si:eq_eri}
\end{equation}
For co-centered $s$-type Gaussian products, this integral is evaluated in closed form,
\begin{equation}
  (KL|MN)_{\Delta z}
  =
  K_{KL}K_{MN}
  \frac{\pi^{5/2}\operatorname{erfcx}(Z)}
  {\sqrt{pq(p+q)}},
  \qquad
  Z=\sqrt{\frac{pq\Delta z^2}{p+q}},
\end{equation}
where $q=\alpha_M+\alpha_N$.  In the far field, Eq.~\eqref{si:eq_coulomb_fit} gives
\begin{equation}
  (KL|MN)_{\Delta z}\simeq
  K_{KL}K_{MN}
  \sum_\ell \eta_\ell(\Delta z)
  \frac{\pi^2}{\Omega_\ell}
  \exp\!\left[-\frac{pq\xi_\ell}{\Omega_\ell}
  |\mathbf P_{KL}-\mathbf P_{MN}|^2\right],
  \qquad
  \Omega_\ell=pq+\xi_\ell(p+q).
  \label{si:eq_eri_fit}
\end{equation}
The corresponding far-field ERI branch was benchmarked by comparing Eq.~\eqref{si:eq_eri_fit} with direct numerical integration for $s$-type Gaussian products. Table~\ref{si:tab_eri_error} spans product exponents from diffuse to compact, different product-center separations $D$, and axial separations from short to long.
\begin{table}[!htbp]
  \centering
  \setlength{\tabcolsep}{4.0pt}
  \caption{Validation of the far-field Gaussian representation for the two-dimensional electron-repulsion integral.  The table compares direct SciPy quadrature with the minimax Gaussian expansion for $s$-type Gaussian products with $p=q=\alpha$, product-center separation $D=|\mathbf P_{KL}-\mathbf P_{MN}|$, and axial separation $\Delta z$.}
  \label{si:tab_eri_error}
  \begin{tabular}{rrrrrr}
    \hline\hline
    $\alpha$ & $D$ & $\Delta z$ & Numerical integral & Absolute error & Relative error \\
    \hline
    $0.02$ & $0.1$ & $0.05$ & $4.348573\times10^{3}$ & $9.39\times10^{-9}$ & $2.16\times10^{-12}$ \\
    $0.02$ & $2$ & $0.05$ & $4.263581\times10^{3}$ & $9.22\times10^{-9}$ & $2.16\times10^{-12}$ \\
    $0.02$ & $0.1$ & $1$ & $3.920349\times10^{3}$ & $1.92\times10^{-8}$ & $4.91\times10^{-12}$ \\
    $0.02$ & $2$ & $1$ & $3.851381\times10^{3}$ & $1.84\times10^{-8}$ & $4.77\times10^{-12}$ \\
    $0.02$ & $0.1$ & $20$ & $1.116927\times10^{3}$ & $1.61\times10^{-8}$ & $1.44\times10^{-11}$ \\
    $0.02$ & $2$ & $20$ & $1.113294\times10^{3}$ & $1.54\times10^{-8}$ & $1.39\times10^{-11}$ \\
    $2$ & $0.1$ & $0.05$ & $4.117665$ & $5.48\times10^{-12}$ & $1.33\times10^{-12}$ \\
    $2$ & $2$ & $0.05$ & $1.344015$ & $1.26\times10^{-12}$ & $9.38\times10^{-13}$ \\
    $2$ & $0.1$ & $1$ & $1.866605$ & $7.03\times10^{-12}$ & $3.76\times10^{-12}$ \\
    $2$ & $2$ & $1$ & $1.113632$ & $1.45\times10^{-12}$ & $1.31\times10^{-12}$ \\
    $2$ & $0.1$ & $20$ & $1.232149\times10^{-1}$ & $4.03\times10^{-11}$ & $3.27\times10^{-10}$ \\
    $2$ & $2$ & $20$ & $1.226087\times10^{-1}$ & $2.34\times10^{-11}$ & $1.91\times10^{-10}$ \\
    $200$ & $0.1$ & $0.05$ & $2.074709\times10^{-3}$ & $1.27\times10^{-14}$ & $6.13\times10^{-12}$ \\
    $200$ & $2$ & $0.05$ & $1.234086\times10^{-4}$ & $4.54\times10^{-14}$ & $3.68\times10^{-10}$ \\
    $200$ & $0.1$ & $1$ & $2.443350\times10^{-4}$ & $4.87\times10^{-14}$ & $1.99\times10^{-10}$ \\
    $200$ & $2$ & $1$ & $1.103675\times10^{-4}$ & $1.43\times10^{-14}$ & $1.30\times10^{-10}$ \\
    $200$ & $0.1$ & $20$ & $1.233670\times10^{-5}$ & $6.57\times10^{-15}$ & $5.32\times10^{-10}$ \\
    $200$ & $2$ & $20$ & $1.227563\times10^{-5}$ & $2.14\times10^{-15}$ & $1.74\times10^{-10}$ \\
    \hline\hline
  \end{tabular}
\end{table}
For off-center near-field separations, the far-field fit is not accurate enough at small $|\Delta z|$.  The Gaussian expansion is therefore replaced by the one-dimensional Hankel form
\begin{equation}
  (KL|MN)_{\Delta z}
  =
  K_{KL}K_{MN}\frac{\pi^2}{pq}
  \int_0^\infty dk\,
  e^{-k|\Delta z|-k^2/(4p)-k^2/(4q)}
  J_0(kD),
  \label{si:eq_eri_hankel}
\end{equation}
with $D=|\mathbf P_{KL}-\mathbf P_{MN}|$.  The $1/k$ factor in the Fourier transform of the shifted Coulomb kernel is canceled by the polar measure, so the radial integral is nonsingular at $k=0$.

The same far-field Gaussian expansion is used for both $V_{en}$ and the ERI. The fit is performed once for the dimensionless reference kernel $(1+x)^{-1/2}$ and rescaled with $x=(\rho/\Delta z)^2$.  The target is sampled on a nonuniform grid with dense linear sampling near the origin and logarithmic sampling over the tail.  A large overcomplete set of geometrically spaced Gaussian exponents is first solved by linear least squares.  Near-zero coefficients are discarded, and the remaining exponents and coefficients are relaxed by nonlinear least squares.  This gives a compact 102-Gaussian representation with a maximum absolute error of $O(10^{-10})$ on the fitting interval and stable extrapolation into diffuse-product tails.

The relevant range is estimated from the Gaussian-product support.  A product exponent $\gamma$ is effectively localized within $R_{99.9}\simeq \sqrt{6.91/\gamma}$.  For the most diffuse exponents used here and the production far-field cutoff $\Delta z=0.05$ Bohr, the part of the integral carrying appreciable weight remains inside the validated high-accuracy window.

We also tested a classical Prony-type exponential-sum construction for the same target kernel.  Although this branch is attractive because it determines the nonlinear exponents and linear coefficients simultaneously, uniform sampling and high-degree root finding became ill-conditioned when more than about 20 Gaussian roots were requested.  The resulting 20-term Prony fit reached only about $10^{-7}$ accuracy inside the fitting interval and diverged rapidly outside it.  We therefore use the redundant minimax/nonlinear-least-squares construction in production.
\begin{figure}[!htbp]
  \centering
  \makebox[\linewidth][c]{%
    \includegraphics[width=0.42\linewidth]{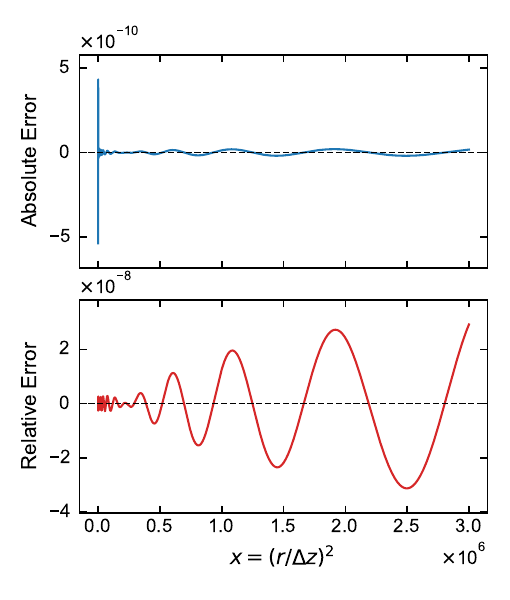}\hspace{0.035\linewidth}%
    \includegraphics[width=0.42\linewidth]{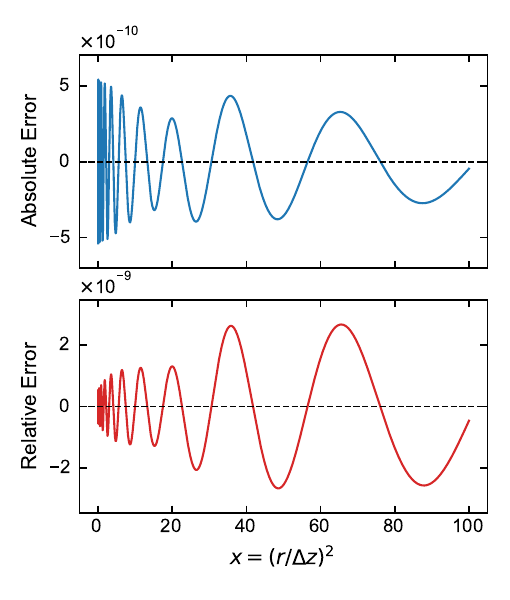}%
  }\\[-0.8em]
  \makebox[\linewidth][c]{%
    \includegraphics[width=0.42\linewidth]{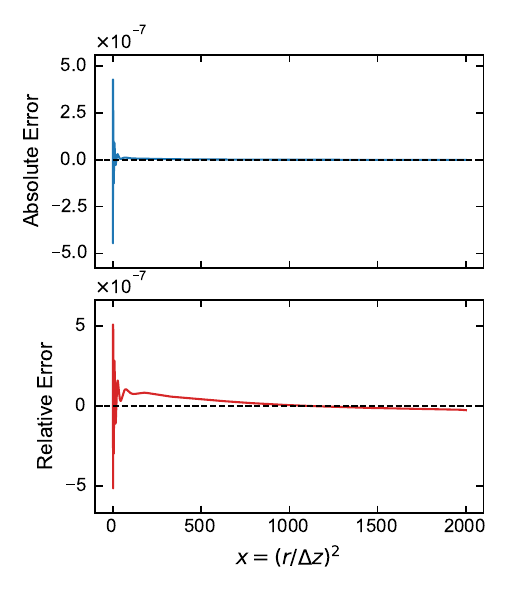}\hspace{0.035\linewidth}%
    \includegraphics[width=0.42\linewidth]{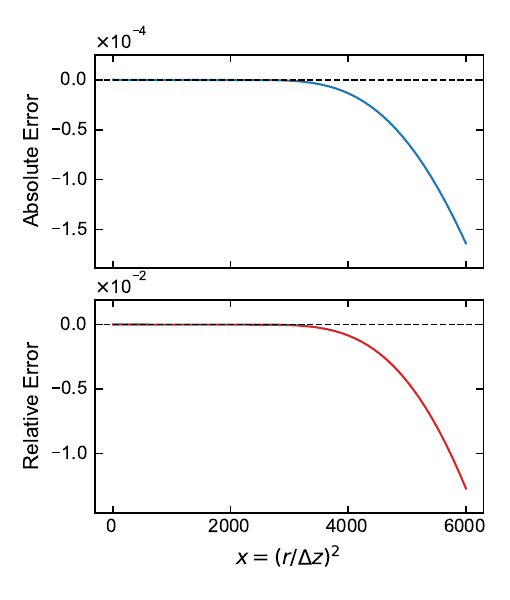}%
  }
  \caption{Error analysis for exponential representations of the shifted Coulomb kernel.  The top row shows the minimax/nonlinear-least-squares Gaussian fit for $(1+x)^{-1/2}$, including the extended asymptotic range and a short-range zoom.  The bottom row shows the 20-term Prony fit tested during development; it is less accurate inside the target window and becomes unstable outside.}
  \label{si:fig_coulomb_fit_prony}
\end{figure}

Higher angular momentum is treated by differentiating the underlying $s$-type integrals with respect to transverse centers. For example,
\begin{equation}
  (x-X_K)e^{-\alpha_K|\boldsymbol\rho-\mathbf R_K|^2}
  =\frac{1}{2\alpha_K}\frac{\partial}{\partial X_K}
  e^{-\alpha_K|\boldsymbol\rho-\mathbf R_K|^2}.
\end{equation}
In the far field, the resulting polynomial Gaussian moments are evaluated algebraically using Gaussian-product recurrences or, equivalently, Isserlis pair contractions.  In the near field, the same derivatives are applied by centered finite differences of the stable $s$-type Hankel integral. 

\begin{figure}[!htbp]
  \centering
    \includegraphics[width=\linewidth]{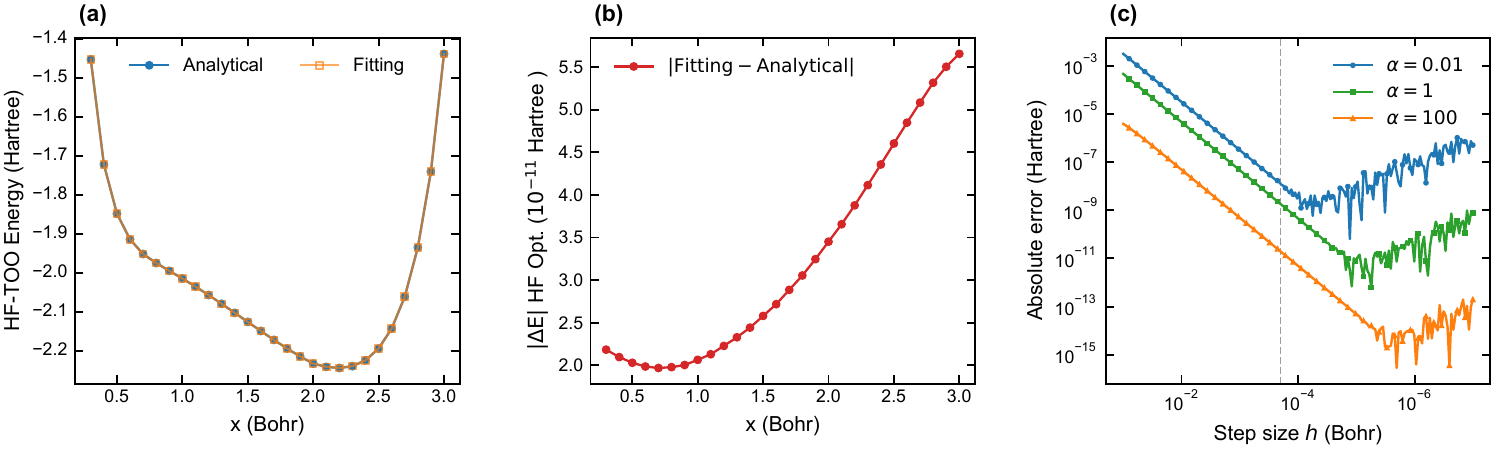}
  
  \caption{Validation of the generalized GDVR integral implementation. \textbf{(a)} Overlay of the analytical co-centered implementation and the forced generalized off-center integral engine (Fitting) for a linear H$_4$ Hartree--Fock potential-energy scan, using $N_z=128$ grid points over $z\in[-6,6]$ Bohr. \textbf{(b)} Absolute energy difference, $|E_{\mathrm{Fitting}}-E_{\mathrm{Analytical}}|$, for the same $H_4$ scan. \textbf{(c)} Finite-difference V-curve showing the absolute error for the off-center \(p_x\)-\(s\) electron--nuclear attraction integral at \(d_z=0.05\) Bohr, evaluated for \(\alpha=0.01\), \(1\), and \(100\). The curve is used to select a stable finite-difference step size; the dashed line indicates the production value, \(h=2\times10^{-4}\) Bohr.}
  \label{si:fig_integrals}
\end{figure}

The finite-difference step was chosen from the V-curve test shown in Figure~\ref{si:fig_integrals}(c), balancing truncation and floating-point cancellation errors across compact and diffuse primitives.  To validate the generalized integration engines as a whole, we also performed a benchmark on linear H$_4$ with $N_z=128$, where analytical co-centered integrals are available.  The forced generalized dispatchers reproduce the exact-branch Hartree-Fock potential-energy curve with a maximum deviation below $5\times10^{-11}$ Hartree over the scan.

\section{Transverse orbital optimization}
\label{si:too}

\subsection{Energy functional}

TOO optimizes the slice-local contraction coefficients $\{\mathbf d_n\}$ on a fixed longitudinal grid. For a many-electron state $|\Psi\rangle$, define the spin-summed one-particle density matrix
\begin{equation}
  \gamma_{nm}=\sum_\sigma
  \langle \Psi|a^\dagger_{n\sigma}a_{m\sigma}|\Psi\rangle
\end{equation}
and the density--density expectation values
\begin{equation}
  \Pi_{nm}=\langle \Psi|\hat n_n\hat n_m|\Psi\rangle,\qquad n\ne m,
  \qquad
  D_n=\langle \Psi|\hat n_{n\uparrow}\hat n_{n\downarrow}|\Psi\rangle .
\end{equation}
The electronic energy in the collocated Hamiltonian can then be written as
\begin{equation}
  E[\mathbf D]=
  \sum_{nm}h_{nm}[\mathbf D]\gamma_{mn}
  +\frac12\sum_{n\ne m}v_{nm}[\mathbf D]\Pi_{nm}
  +\sum_n U_n[\mathbf D]D_n
  +V_{\rm NN}.
  \label{si:eq_too_energy}
\end{equation}
Unlike a general orbital optimization in a GTO basis, the two-electron part of Eq.~\eqref{si:eq_too_energy} requires only density--density elements of the 2-RDM. This keeps DMRG-TOO feasible in the one-transverse-orbital representation.

To make the derivative structure explicit, write the primitive-basis one-electron matrix elements as
\begin{equation}
  h^{KL}_{nm}=\langle \phi_n g_K|-\tfrac12\nabla^2+V_{\rm en}|\phi_m g_L\rangle
\end{equation}
and the collocated primitive-pair interaction as
\begin{equation}
  (KL|MN)_{z_n-z_m}=
  \iint \frac{g_K(\boldsymbol\rho_1)g_L(\boldsymbol\rho_1) g_M(\boldsymbol\rho_2)g_N(\boldsymbol\rho_2)}
  {\sqrt{|\boldsymbol\rho_1-\boldsymbol\rho_2|^2+(z_n-z_m)^2}} d\boldsymbol\rho_1d\boldsymbol\rho_2.
  \label{si:eq_primitive_pair_kernel}
\end{equation}
The contracted one-electron matrix and interaction are
\begin{align}
  h_{nm} &= \sum_{KL}d^*_{nK}h^{KL}_{nm}d_{mL},\\
  v_{nm} &= \sum_{KLMN}d^*_{nK}d_{nL}d^*_{mM}d_{mN}
  (KL|MN)_{z_n-z_m}.
\end{align}
For complex coefficients, the Wirtinger derivative with respect to $d^*_{nK}$ gives
\begin{equation}
  \frac{\partial E}{\partial d^*_{nK}}=
  \sum_{mL}\gamma_{nm}h^{KL}_{nm}d_{mL}
  +\sum_{mLMN}\Pi_{nm}\,
  d_{nL}d^*_{mM}d_{mN}
  (KL|MN)_{z_n-z_m},
  \label{si:eq_too_gradient_complex}
\end{equation}
with the on-slice term included by setting $m=n$ and replacing $\Pi_{nn}$ by the appropriate opposite-spin double occupation contribution.  In the real implementation used here, the coefficients and primitive functions are real, so the ordinary real derivative contains the bra and ket contributions simultaneously,
\begin{equation}
  \frac{\partial E}{\partial d_{nK}}=
  2\sum_{mL}\gamma_{nm}h^{KL}_{nm}d_{mL}
  +2\sum_{mLMN}\Pi_{nm}\,
  d_{nL}d_{mM}d_{mN}
  (KL|MN)_{z_n-z_m}.
  \label{si:eq_too_gradient_real}
\end{equation}

The Hessian is partitioned into slice blocks. In the production optimizer,
only the diagonal block $\mathbf H_{nn}$ is evaluated for the active slice,
with the density matrices and all $\mathbf d_{m\ne n}$ held fixed.
Cross-slice Hessian blocks are not assembled.

\subsection{Slice-wise constrained Newton sweep}

To stabilize directions of negative curvature, the active Hessian block is
adaptively level shifted,
\begin{equation}
  \widetilde{\mathbf H}_{nn}
  =\mathbf H_{nn}+\lambda_n^{\rm ridge}\mathbf I,
  \qquad
  \lambda_n^{\rm ridge}=
  \max\!\left[
    \lambda_{\rm ridge},\,
    \lambda_{\rm ridge}-\lambda_{\min}(\mathbf H_{nn})
  \right].
  \label{si:eq_too_level_shift}
\end{equation}
The normalization-constrained Newton step is then obtained from
\begin{equation}
  \begin{bmatrix}
    \widetilde{\mathbf H}_{nn} & \mathbf S\mathbf d_n\\
    \mathbf d_n^\dagger\mathbf S & 0
  \end{bmatrix}
  \begin{bmatrix}
    \Delta\mathbf d_n\\
    \Delta\lambda_n
  \end{bmatrix}
  =
  -\begin{bmatrix}
    \mathbf g_n\\
    0
  \end{bmatrix}.
  \label{si:eq_too_local_kkt}
\end{equation}
The zero in the constraint residual follows because $\mathbf d_n$ is
normalized before every update. If the computed direction is not a descent
direction, its sign is reversed. Its overlap-metric norm is bounded according
to
\begin{equation}
  \alpha_n=
  \min\!\left(
    1,\,
    \frac{R}
    {\sqrt{\Delta\mathbf d_n^\dagger
    \mathbf S\Delta\mathbf d_n}}
  \right),
  \qquad
  \mathbf d_n\leftarrow
  \frac{\mathbf d_n+\tau\alpha_n\Delta\mathbf d_n}
  {\sqrt{
  (\mathbf d_n+\tau\alpha_n\Delta\mathbf d_n)^\dagger
  \mathbf S
  (\mathbf d_n+\tau\alpha_n\Delta\mathbf d_n)}} .
  \label{si:eq_too_bounded_update}
\end{equation}
Here, $R$ is the step bound and $\tau$ is the update factor. If the local KKT
system is singular, a scaled steepest-descent step is used as a numerical
fallback.

One sweep visits the slices in forward and backward order. After one or more
sweeps, the Hamiltonian is rebuilt and the HF or DMRG state is reoptimized.
These basis and wavefunction updates are alternated until the total energy
converges. For HF-TOO, the density--density expectation values are obtained
from the HF one-particle density matrix through Wick factorization. For
DMRG-TOO, they are evaluated from the DMRG reduced density matrices.

The production implementation uses a baseline ridge parameter $\lambda_{\rm ridge}=0.5$ and a trust radius $R=1.0$ unless otherwise stated.  A TOO macro-iteration consists of sweeping over the active slices, rebuilding the Hamiltonian in the updated basis, and recomputing the HF or DMRG state.  In the HF-TOO calculations reported here, the orbital-optimization loop is stopped when the energy change falls below $10^{-6}$ Hartree, with the coefficient update norm monitored as an additional stability diagnostic. This threshold is not used as a DMRG-TOO stopping criterion. In DMRG-TOO, a converged DMRG wavefunction supplies $\gamma$ and $\Pi$, the transverse basis is updated, and the DMRG state is reoptimized in the new basis.

\begin{figure}[!htbp]
  \centering
  \includegraphics[width=0.45\linewidth]{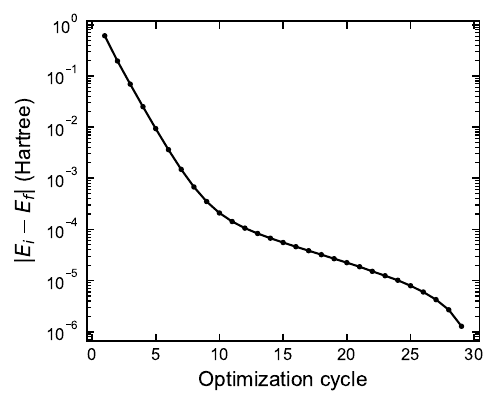}\hspace{0.035\linewidth}
  \includegraphics[width=0.45\linewidth]{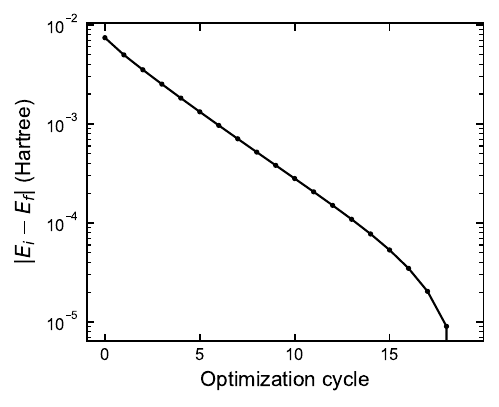}
  \caption{Convergence of transverse orbital optimization.  The left panel shows the HF-TOO convergence, and the right panel shows the DMRG-TOO convergence for the representative H$_4$ calculations.  In both cases the transverse contractions are optimized by the constrained Newton update described in the text; for DMRG-TOO the orbital update is alternated with reoptimization of the MPS in the updated basis.}
  \label{si:fig_too_convergence}
\end{figure}

\section{Longitudinal orbital contraction}
\label{si:loc}

\subsection{Subspace selection and relocalization}

For static ground-state calculations on longer chains, the full longitudinal DVR grid is contracted after transverse orbital optimization. The spin-summed 1-RDM in the GDVR slice basis is diagonalized:
\begin{equation}
  \sum_{n'}\gamma_{nn'}U_{n'\alpha}=\lambda_\alpha U_{n\alpha},
\end{equation}
The $N_{\rm LO}$ most occupied natural orbitals are retained, thereby trimming weakly occupied combinations according to their natural occupations. Because the retained natural orbitals are generally delocalized, spatial order is restored by diagonalizing the projected position operator:
\begin{equation}
  \mathbf Z=\mathbf U^\dagger\mathbf z\mathbf U,
  \qquad
  \sum_\beta Z_{\alpha\beta}V_{\beta i}=z_iV_{\alpha i}.
\end{equation}
The resulting relocalized orbitals are
\begin{equation}
  \psi_i(\mathbf r)=\sum_n W_{ni}\chi_n(\mathbf r),
  \qquad
  \mathbf W=\mathbf U\mathbf V,
\end{equation}
and are ordered by the projected centers $z_i$. This preserves a one-dimensional DMRG ordering.

\subsection{Transformed Hamiltonian and RDMs}

Because LOC mixes DVR slices, it converts the density--density interaction back to a general four-index interaction in the contracted basis:
\begin{equation}
  \widetilde v_{ijkl}=\sum_{nm}v_{nm}
  W^*_{ni}W_{nj}W^*_{mk}W_{ml}.
  \label{si:eq_transformed_eri}
\end{equation}
No tensor elements are discarded in the production LOC Hamiltonian.  Local GDVR-slice observables are evaluated by back-transforming the LOC-basis RDMs.  For example, the spin-resolved 1-RDM is transformed as
\begin{equation}
  \gamma^{\sigma,{\rm slice}}_{nm}
  =
  \sum_{ij}W_{ni}\gamma^{\sigma,{\rm LOC}}_{ij}W^*_{mj}.
  \label{si:eq_slice_rdm1}
\end{equation}
For a Hartree--Fock reference, the double occupations and off-diagonal connected spin correlations can then be evaluated directly from this transformed 1-RDM by Wick contraction:
\begin{align}
  D_n^{\rm HF}
  &=
  \langle \hat n_{n\uparrow}\hat n_{n\downarrow}\rangle_{\rm HF}
  =
  \gamma^{\uparrow,{\rm slice}}_{nn}\gamma^{\downarrow,{\rm slice}}_{nn},
  \label{si:eq_double_occ_hf}\\
  C^{zz,{\rm HF}}_{nm}
  &=
  -\frac14\left(
  \gamma^{\uparrow,{\rm slice}}_{nm}\gamma^{\uparrow,{\rm slice}}_{mn}
  +
  \gamma^{\downarrow,{\rm slice}}_{nm}\gamma^{\downarrow,{\rm slice}}_{mn}
  \right),\qquad n\ne m.
  \label{si:eq_czz_hf}
\end{align}

For the correlated DMRG state, we first back-transform the normal-ordered two-particle RDM from the LOC basis to the full GDVR slice basis:
\begin{align}
  \Gamma^{\sigma\tau,{\rm LOC}}_{ij,kl}
  &=\langle b^\dagger_{i\sigma}b^\dagger_{k\tau}
  b_{l\tau}b_{j\sigma}\rangle,
  \label{si:eq_normal_ordered_rdm2}\\
  \Gamma^{\sigma\tau,{\rm slice}}_{nm}
  &=\langle a^\dagger_{n\sigma}a^\dagger_{m\tau}
  a_{m\tau}a_{n\sigma}\rangle\nonumber\\
  &=\sum_{ijkl}W^*_{ni}W_{nj}W^*_{mk}W_{ml}
  \Gamma^{\sigma\tau,{\rm LOC}}_{ij,kl}.
  \label{si:eq_normal_ordered_pair_transform}
\end{align}
The physical density-pair expectation then follows from the canonical anticommutation relations in the full slice basis:
\begin{equation}
  \mathcal P^{\sigma\tau,{\rm slice}}_{nm}
  =\langle \hat n_{n\sigma}\hat n_{m\tau}\rangle
  =\Gamma^{\sigma\tau,{\rm slice}}_{nm}
  +\delta_{\sigma\tau}\delta_{nm}\,
  \gamma^{\sigma,{\rm slice}}_{nn}.
  \label{si:eq_density_pair_transform}
\end{equation}
Because LOC truncates the orbital space, $\mathbf W\mathbf W^\dagger\ne\mathbf I$.
A direct transformation of the LOC density-product RDM instead gives a product of separately projected density operators.
The normal-ordered transformation above preserves the canonical contact term for the original full-GDVR observable.
With this definition of $\mathcal P$, the double occupations and connected spin correlations are

\begin{align}
  D_n^{\rm DMRG}
  &=
  \mathcal P^{\uparrow\downarrow,{\rm slice}}_{nn},
  \label{si:eq_double_occ_dmrg}\\
  C^{zz,{\rm DMRG}}_{nm}
  &=
  \frac14\left(
  \mathcal P^{\uparrow\uparrow,{\rm slice}}_{nm}
  -
  \mathcal P^{\uparrow\downarrow,{\rm slice}}_{nm}
  -
  \mathcal P^{\downarrow\uparrow,{\rm slice}}_{nm}
  +
  \mathcal P^{\downarrow\downarrow,{\rm slice}}_{nm}
  \right)
  -
  \langle \hat S^z_n\rangle\langle \hat S^z_m\rangle .
  \label{si:eq_czz_dmrg}
\end{align}
The contact contribution to $C^{zz}_{nm}$ is $\delta_{nm}(\gamma^{\uparrow,{\rm slice}}_{nn}+\gamma^{\downarrow,{\rm slice}}_{nn})/4$.
It vanishes for $n\ne m$, so masking the diagonal in the heat maps leaves the physical off-diagonal correlations unchanged.
For a Hartree--Fock determinant, these expressions reduce to the Wick-contraction formulas given above.
This back-transformation is used only for analysis; the DMRG variational optimization is performed in the contracted basis.

\section{Static DMRG construction and convergence}
\label{si:dmrg}

Each maximum MPO bond dimension reported in the main text was measured after constructing the corresponding MPO with the bipartite-graph AutoMPO method of Ren et al.~\cite{ren_general_2020}, as adapted in \textsc{PyQED}. The resulting MPO tensors were then compressed using the same QR-based numerical procedure. For the one-transverse-orbital GDVR Hamiltonian before LOC, the electron--electron interaction has the collocated density--density form and therefore produces a compact operator-string representation. For GTO and LOC-GDVR Hamiltonians, the transformed interaction is a general four-index tensor; these Hamiltonians were nevertheless passed through the same ordering, string-merging, automatic-construction, and compression pipeline so that the comparison reflects the Hamiltonian structure rather than a different MPO construction protocol.

The H$_4$ and H$_{20}$ static DMRG calculations used spin-orbital MPS chains with local dimension two. For spatial orbital $i$, sites $2i$ and $2i+1$ represent its spin-up and spin-down orbitals, respectively. One-electron terms are inserted as $a^\dagger_{p\sigma}a_{q\sigma}$ in both spin sectors, while the one-transverse-orbital Coulomb term is inserted as products of number operators. Fermionic signs are fixed before the terms are sent to AutoMPO: each fermionic string is reordered by site index, the sign from the required swaps is included, and Jordan--Wigner $\sigma_z$ parity strings are inserted between separated fermionic operators when the parity requires it. Matrix elements smaller than $10^{-10}$ are discarded during term generation, and the dense MPO tensors are thresholded at the same level after construction.

Identical ordered local-operator strings are merged algebraically before numerical compression. The resulting tensors are converted to the DMRG layout $(b_L,b_R,s_{\rm out},s_{\rm in})$ and, in production calculations, to a block-sparse representation using charge and $S_z$ symmetries. The symmetry labels are $U(1)_{\rm charge}\times U(1)_{S_z}$: the empty local state has quantum number $(0,0)$, an occupied spin-up site has $(1,+1)$, and an occupied spin-down site has $(1,-1)$ in the integer convention used. The global target sector fixes the total electron number and spin projection, $(N_e,2S_z)$, throughout the DMRG sweeps. Because total spin is not an imposed $SU(2)$ symmetry, singlet character was verified from $\langle\hat{\mathbf S}^2\rangle$. For the H$_{20}$ ground state, the singlet was additionally targeted by optimizing the spin-penalized Hamiltonian $\hat H_{\rm SP}=\hat H+\lambda_S\hat{\mathbf S}^2$ with $\lambda_S=0.01$ for both GDVR and GTO; the resulting states satisfied $\langle\hat{\mathbf S}^2\rangle<1.1\times10^{-7}$ across the bond-alternation scan.

The tensor-network variational space was controlled by the maximum MPS bond dimension $D$. The linear H$_{20}$ calculations used $D=400$ for both GDVR and GTO. Both representations used the same 58 nuclear geometries and active spaces of 20 electrons in 12 spatial orbitals. GTO energies, double occupations, and densities were evaluated from the same saved singlet states. Figure~\ref{si:fig_mps_bond_convergence} shows the ground-state energy convergence with respect to $D$ for a representative linear H$_4$ geometry with $N_z=128$ spatial GDVR orbitals, corresponding to 256 spin-orbital MPS sites. The energy is converged to sub-milliHartree accuracy at $D=40$ for this H$_4$ benchmark.

\begin{center}
  \centering
  \IfFileExists{si_figures/si_mps_bond_convergence.pdf}{%
    \includegraphics[width=0.5\linewidth]{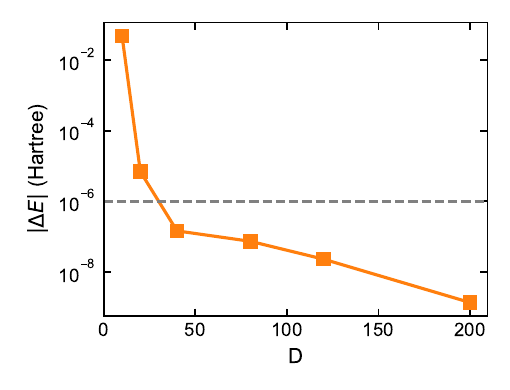}%
  }{%
    \placeholderfigure{MPS CONVERGENCE PLACEHOLDER}{MPS bond-dimension convergence for the representative linear H$_4$ DMRG-TOO calculation.}%
  }
  \refstepcounter{figure}\label{si:fig_mps_bond_convergence}
  \parbox{0.92\linewidth}{\small FIG.~\thefigure.  Convergence of the GDVR-DMRG ground-state energy with respect to the MPS bond dimension $D$ for a linear H$_4$ chain.  The atomic coordinates are $(-3.6,-2.4,2.4,3.6)$ Bohr, and $N_z=128$ longitudinal DVR grid points between $-6$ and $6$ Bohr are used.  The energy rapidly stabilizes, demonstrating sub-milliHartree accuracy by $D=40$.}
\end{center}

\section{Longitudinal DVR grid convergence}
\label{si:nz_convergence}

\begin{figure}[!htbp]
  \centering
  \includegraphics[width=0.48\linewidth]{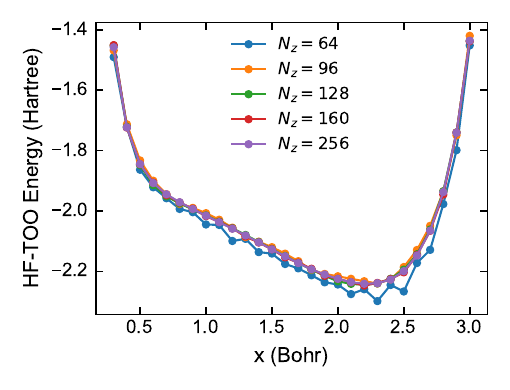}\hfill
  \includegraphics[width=0.48\linewidth]{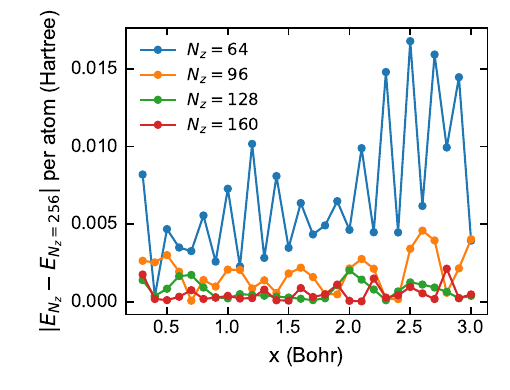}
  \caption{Convergence of the GDVR Hartree-Fock potential-energy curve with respect to the number of longitudinal DVR grid points $N_z$.  The test system is a linear H$_4$ chain with atomic coordinates $(-3.6,-x,x,3.6)$ Bohr, evaluated in the longitudinal box $[-6,6]$ Bohr.  The left panel shows the superimposed potential-energy curves, while the right panel shows the absolute energy differences relative to the densest grid, $N_z=256$.  The results show that $N_z=128$, corresponding to an effective grid spacing $\Delta z=L/(N_z+1)\approx0.093$ Bohr, is sufficient to eliminate visible longitudinal discretization error for this benchmark.}
  \label{si:fig_nz_convergence}
\end{figure}

The MPS bond dimension controls the variational accuracy of the tensor-network state for a fixed one-particle basis, whereas longitudinal DVR convergence controls the real-space discretization error of the GDVR basis itself.  We therefore test $N_z$ independently at the HF-TOO level before using the grid for correlated calculations.  The benchmark in Fig.~\ref{si:fig_nz_convergence} uses a linear H$_4$ scan in a fixed box and compares the potential-energy curve as the number of longitudinal sine-DVR points is increased.

\section{TDDMRG formulation and numerical parameters}
\label{si:td_dmrg}

\subsection{Propagation scheme}

For the H$_{10}$ real-time calculations, the TOO-GDVR basis was retained without LOC. Each GDVR spatial orbital was represented by one MPS site with local states $|0\rangle$, $|\uparrow\rangle$, $|\downarrow\rangle$, and $|\uparrow\downarrow\rangle$. Thus, the two spin orbitals associated with each spatial orbital were grouped into a four-state local Hilbert space. The field-free Hamiltonian $\hat H_0$ was constructed directly from the GDVR one-electron matrix and slice-resolved density--density Coulomb interactions.

Both the H$_{10}$ ground-state DMRG optimization and the subsequent TDVP propagation used the block-sparse $U(1)_{\rm charge}\times U(1)_{S_z}$ representation. The four local states carry quantum numbers $(0,0)$, $(1,+1)$, $(1,-1)$, and $(2,0)$, respectively, and the global sector $(N_e,2S_z)$ was fixed throughout both the ground-state sweeps and the propagation.

The length-gauge field coupling for a $z$-polarized pulse is
\begin{equation}
  \hat H_E(t)=E_z(t)\sum_{n\sigma}z_n\hat n_{n\sigma},
\end{equation}
where $z_n$ is the longitudinal sine-DVR grid point.  In the spatial-site implementation this field term is diagonal in the local occupations, and the field step is applied exactly.  For a time interval $\tau$, the field-only factor on site $n$ is
\begin{equation}
  \hat U_E(t,\tau)
  =
  \prod_n
  \operatorname{diag}
  \left(
  1,
  e^{-i\tau E_z(t)z_n},
  e^{-i\tau E_z(t)z_n},
  e^{-2i\tau E_z(t)z_n}
  \right)_n .
\end{equation}
The production H$_{10}$ calculations use the one-site projector-splitting TDVP integrator in the fixed Abelian sector, with local Krylov exponentiation of the projected effective Hamiltonians.  The default Krylov dimension is 12 and the Krylov tolerance is $10^{-13}$.  Because one-site TDVP preserves the MPS bond dimension during a step, the propagated variational space is controlled by the maximum MPS bond dimension $D$; the H$_{10}$ production runs use $D=40$. 

The TDVP local equations are evaluated in a matrix-free form.  At each
one-site update, the left environment, local MPO tensor, and right environment
define the projected effective Hamiltonian acting on the active MPS tensor.
The action of the local exponential is computed by a Lanczos Krylov
approximation to $\exp(-i\hat H_{\rm eff}\delta t)$, using the Krylov settings
given above.  In the Abelian backend this operation is performed within the
allowed charge and $S_z$ blocks, so the state remains in the target
$(N_e,2S_z)$ sector.  The diagonal laser and CAP factors are not treated by
Krylov; they are applied exactly as local occupation-dependent phases and
damping factors in the Strang split step.

For the driven calculations the local diagonal step is Strang split around
the field-free TDVP step,
\begin{equation}
  |\Psi(t+\Delta t)\rangle
  \simeq
  \hat U_{\rm loc}(t+\Delta t/2,\Delta t/2)\,
  \mathcal U_{\rm TDVP}[\hat H_0,\Delta t]\,
  \hat U_{\rm loc}(t+\Delta t/2,\Delta t/2)\,
  |\Psi(t)\rangle ,
\end{equation}
where $\hat U_{\rm loc}$ includes both the laser field and the absorber
defined below.  The TDVP tensors are renormalized after the nonunitary local
steps, and the discarded norm is recorded as a diagnostic.

\subsection{Pulse, simulation box, and absorber}

The applied field is
\begin{equation}
  E_z(t)=E_0\sin^2\!\left(\frac{\pi t}{T}\right)\sin(\omega t),
  \qquad
  T=N_{\rm cyc}\frac{2\pi}{\omega},
  \label{si:eq_td_pulse}
\end{equation}
for $0\le t\le T$, and is zero otherwise.  The H$_{10}$ runs use
$\omega=0.05841455452769231$ a.u., corresponding to a 780 nm carrier
wavelength, and $N_{\rm cyc}=2$, giving
$T=215.1239655247545$ a.u.  The time step is
$\Delta t=0.1$ a.u.; therefore $2152$ TDVP steps are taken, with the final
saved time at $215.2$ a.u.  The field amplitudes are
$E_0=0$, $0.016880323915389028$, and $0.11936191509197033$ a.u. for the
field-free, $10^{13}$ W cm$^{-2}$, and $5\times10^{14}$ W cm$^{-2}$ cases,
respectively.

Outgoing density is absorbed by a diagonal complex absorbing potential (CAP)
added to the real-time Hamiltonian,
\begin{equation}
  \hat H_{\rm CAP}
  =
  -i\sum_{n\sigma} W_n \hat n_{n\sigma}.
  \label{si:eq_cap_hamiltonian}
\end{equation}
The nonnegative CAP profile is evaluated on the GDVR grid as
\begin{equation}
  W_n=\eta_{\rm CAP}\,s_n^p,
  \qquad
  s_n=
  \begin{cases}
  (z_{\rm L}+w_{\rm CAP}-z_n)/w_{\rm CAP}, & z_n<z_{\rm L}+w_{\rm CAP},\\
  (z_n-z_{\rm R}+w_{\rm CAP})/w_{\rm CAP}, & z_n>z_{\rm R}-w_{\rm CAP},\\
  0, & \text{otherwise},
  \end{cases}
  \label{si:eq_cap_profile}
\end{equation}
where $z_{\rm L}$ and $z_{\rm R}$ are the first and last longitudinal DVR grid
points.  In the representative H$_{10}$ calculations, the simulation box is
$[-18,18]$ Bohr with $N_z=64$ sine-DVR points, and the absorber uses
$w_{\rm CAP}=3.5$ Bohr, $p=2$, and $\eta_{\rm CAP}=1$ a.u.  Equivalently, the CAP occupies the
outer $3.5$ Bohr on each side of the sampled longitudinal grid.  The run
metadata labels this as the nominal box-edge absorber region
$|z|\gtrsim 14.5$ Bohr.  With the sine-DVR grid points themselves, the
nonzero profile begins at $|z|\simeq 13.95$ Bohr because the endpoints of the
box are not included as DVR points.

Combining Eqs.~\eqref{si:eq_td_pulse}--\eqref{si:eq_cap_profile}, the local
factor used in the split step is
\begin{equation}
  \hat U_{\rm loc}(t,\tau)
  =
  \prod_n
  \operatorname{diag}
  \left(
  1,
  e^{-i\tau E_z(t)z_n-\tau W_n},
  e^{-i\tau E_z(t)z_n-\tau W_n},
  e^{-2i\tau E_z(t)z_n-2\tau W_n}
  \right)_n .
\end{equation}
The saved TDDMRG output records the field, dipole, force acceleration,
TDVP truncation diagnostic, and the pre-renormalization norm squared at every
step.  For CAP runs, the cumulative product of these norm factors is used as
the estimated survival probability before stepwise renormalization.

\subsection{Observables during CAP propagation}
\label{si:sec_cap_observables}

The GDVR density and dipole are evaluated from the normalized MPS after the nonunitary propagation steps. For an unnormalized propagated state $|\widetilde\Psi(t)\rangle$, this convention is
\begin{equation}
  \langle\hat O\rangle_{\rm norm}(t)
  =\frac{\langle\widetilde\Psi(t)|\hat O|\widetilde\Psi(t)\rangle}
  {\langle\widetilde\Psi(t)|\widetilde\Psi(t)\rangle}.
  \label{si:eq_cap_normalized_observable}
\end{equation}
The density reconstruction explicitly divides each local expectation value by the saved state's norm squared. On the uniform sine-DVR grid, the axial electron density and electronic dipole are
\begin{align}
  \rho(z_n,t)&=\frac{\langle\hat n_n\rangle_{\rm norm}(t)}{\Delta z},
  &\Delta z&=\frac{2L_z}{N_z+1},
  \label{si:eq_cap_density}\\
  \mu_z(t)&=-\sum_n z_n\langle\hat n_n\rangle_{\rm norm}(t),
  &\hat n_n&=\hat n_{n\uparrow}+\hat n_{n\downarrow},
  \label{si:eq_cap_dipole}
\end{align}
where atomic units are used. Thus $\Delta z\sum_n\rho(z_n,t)=N_e=10$ in the fixed-particle-number sector. These observables describe the normalized surviving many-electron state; the displayed density is not multiplied by the cumulative norm factor.

The responses shown in the main text subtract a field-free propagation with the same geometry, initial state, and CAP:
\begin{align}
  \Delta\rho_E(z_n,t)&=\rho_E(z_n,t)-\rho_{E=0}(z_n,t),\\
  \Delta\mu_z(t)&=\mu_z^E(t)-\mu_z^{E=0}(t).
  \label{si:eq_cap_response}
\end{align}
The field-free output is linearly interpolated onto the driven time grid when needed. The fixed nuclear dipole cancels in this subtraction.

Norm attenuation is recorded separately. If $q_{k,a}$ is the norm squared immediately before renormalization at substep $a$ of step $k$, the saved cumulative diagnostic is
\begin{equation}
  P_{\rm est}(t_m)=\prod_{k=1}^{m}q_k,
  \qquad q_k=\prod_a q_{k,a}.
  \label{si:eq_cap_norm_diagnostic}
\end{equation}
This product reconstructs the norm factors removed by stepwise renormalization and is not used to rescale the reported density or dipole responses.

\subsection{Full GDVR/GTO comparison}

To compare the AFM GTO and GDVR time-dependent density responses across field strengths, we use a scalar-normalized difference rather than a pointwise relative error.  For each intensity $I$, the plotted quantity is
\begin{equation}
  R_I(z,t)=
  \frac{\Delta\rho_E^{\rm GTO}(z,t)-\Delta\rho_E^{\rm GDVR}(z,t)}
       {A_I},
  \qquad
  A_I=P_{99}\!\left(|\Delta\rho_E^{\rm GDVR}(z,t)|\right),
\end{equation}
where $P_{99}$ denotes the 99th percentile over the GDVR AFM response map at the same intensity.  This normalization reports the GTO--GDVR discrepancy as a fraction of the characteristic GDVR response amplitude and avoids singular artifacts where the instantaneous density response crosses zero.

\begin{figure}[!htbp]
  \centering
    \includegraphics[width=0.38\linewidth]{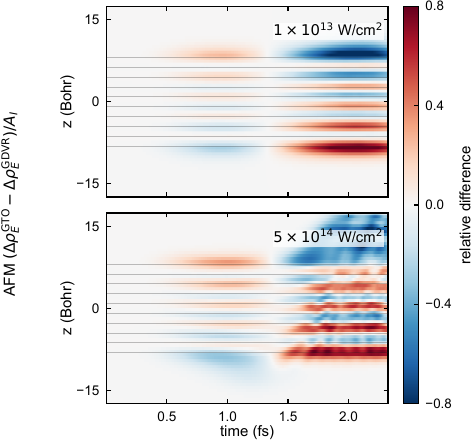}
  \caption{Relative AFM GTO--GDVR density-response difference for the H$_{10}$ TDDMRG calculations.  The GTO response is interpolated onto the GDVR time and longitudinal grids before subtraction.  Each row is divided by the 99th-percentile absolute GDVR response amplitude $A_I$ for the corresponding laser intensity, so both rows share a dimensionless color scale and show method disagreement relative to the driven response size rather than the absolute field-induced density amplitude.}
  \label{si:fig_td_comparison}
\end{figure}


\bibliographystyle{apsrev4-1}
\makeatletter
\immediate\write\@auxout{\string\citation{apsrev41Control}}
\makeatother
\bibliography{references}